\documentclass[reprint, amsmath, amssymb, aps, prapplied, longbibliography,
superscriptaddress, floatfix]{revtex4-2}

\usepackage{graphicx}
\usepackage{dcolumn}
\usepackage{bm}
\usepackage{placeins}
\usepackage[hidelinks]{hyperref}
\hypersetup{
    pdftitle={Same Macroscopic Fields, Different Local Mechanical Loads: An
Electromechanical Closure Diagnostic},
    pdfauthor={Bela Schulte Westhoff}
}

\AddToHookNext{shipout/foreground}{%
  \put(0,-30){\makebox[\paperwidth][c]{%
    \begin{minipage}{0.92\paperwidth}
      \centering\fontsize{8}{10}\selectfont
      Author's accepted manuscript. Accepted for publication in
      Physical Review Applied.\\
      \href{https://doi.org/10.1103/8s4n-1fvh}{doi:10.1103/8s4n-1fvh}
      \quad\textcopyright\ 2026 Bela Schulte Westhoff.
      Licensed under
      \href{https://creativecommons.org/licenses/by/4.0/}{CC BY 4.0}.
    \end{minipage}%
  }}%
}

\begin{document}

\title{Same Macroscopic Fields, Different Local Mechanical Loads: An
Electromechanical Closure Diagnostic}

\author{Bela Schulte Westhoff}
\email{schultewesthoff@tu-berlin.de}
\affiliation{Technische Universit{\"a}t Berlin, 10587 Berlin, Germany}

\date{September 22, 2026}

\begin{abstract}
Continuum electromechanical models require bulk forces and surface tractions at
the resolution of the target mechanical prediction. Agreement in macroscopic
electromagnetic fields, or even in total force, does not by itself establish
that these local loads are determined. Starting from microscopic carrier
balances, we formulate an output-first minimum-closure diagnostic that separates
two ordered questions: transmission closure \(\mathcal C_T\) specifies how
Lorentz forces on carriers reach the selected mechanical host, whereas
projection closure \(\mathcal C_P\) asks whether the retained electromagnetic
state determines the required load once transmission is fixed. Two controlled
equal-state comparisons isolate these noninterchangeable failure modes. In a
uniform prescribed external field, bound dipoles and individually anchored
charges have the same retained electromagnetic state and retained projection of
the applied-field carrier loading, yet produce different host loads because
their support topologies transmit endpoint forces differently. With transmission
fixed, aligned and staggered line-dipole arrangements have the same retained
polarization and continuum field, yet produce different boundary tractions
because registry-dependent near-field correlations omitted by retention survive
as an interfacial load. These witnesses establish structural nonuniqueness
within the declared model classes, rather than universal material magnitudes.
The diagnostic stops when global balance fixes the requested total force or
torque on the receiving system; otherwise it establishes transmission before
testing whether a projection residual affects the selected output above
tolerance. Missing closure may be supplied by a support or carrier-kinetic
model, targeted reconstruction, or an equivalent validated reduced law. A
macroscopic load law is therefore sufficient whenever transmission is fixed or
irrelevant and all output-relevant residuals are negligible or represented.
\end{abstract}

\maketitle

\section{Introduction and Scope}
\label{sec:force_density_literature}

To predict motion or deformation, a continuum-mechanical model requires the
force supplied by the electromagnetic subsystem. Its local momentum balance may
be written schematically as
\begin{equation}
    \rho\mathbf{a}
    =
    \nabla\cdot\boldsymbol{\sigma}_{\mathrm{mech}}
    +
    \mathbf{f}_{\mathrm{other}}
    +
    \mathbf{f}_{\mathrm{em}} .
    \label{eq:mechanical_momentum_balance_intro}
\end{equation}
Here $\rho$ is the continuum mass density, $\mathbf a$ is the material
acceleration of the continuum velocity $\mathbf v$, and $\mathbf f_{\rm other}$
is the force density assigned to other loading channels in the selected balance.
The tensor $\boldsymbol{\sigma}_{\mathrm{mech}}$ denotes the constitutive stress
assigned to the selected mechanical model, whereas $\mathbf f_{\rm em}$ denotes
the load transferred from the selected electromagnetic ledger. This partition
concerns their roles in the continuum model, not the microscopic origin of the
interactions. Depending on the formulation, this load may enter as bulk force
densities and boundary tractions or through an electromagnetic stress. The
required resolution of $\mathbf f_{\rm em}$ is set by the selected output and
target accuracy, not necessarily by the electromagnetic field resolution.
Equation~\eqref{eq:mechanical_momentum_balance_intro} is therefore understood in
the weak or distributional sense.

The spatial distribution of this load matters whenever the requested output
depends on deformation rather than only on a total resultant. Two modeling
workflows that predict the same total force but different spatial distributions
of bulk force and surface traction can yield different stress, strain, interface
shape, modal amplitude, or fracture response. Experiments and established
interface models demonstrate the output relevance of local loading in optical
modal response and measured deformation
\cite{XiEtAl2021,WangWangZhangChanChan2018}, transiently separated bulk and
surface forces \cite{AstrathEtAl2022}, drop-interface shape
\cite{VizikaSaville1992}, crack-face traction \cite{RicoeurKuna2009}, and
piezoelectret response \cite{WanFanZhong2012}. Coupled
electromagnetic-deformation models in biological cells provide a broader
continuum setting \cite{TorbatiMozaffariLiuSharma2022}. Electroelastic,
ferroelectric, and magnetoelastic models encode the same handoff through
deformation-dependent energies, eigenstrains, domain variables, or multiscale
laws \cite{SuoZhaoGreene2008,%
Shkel2007,%
ZhaoSuo2010PRL,%
BalakrishnaHuberLandis2014,%
DanielHubertBuironBillardon2008,%
CaoCai2005}.

For local mechanical loading, macroscopic electromagnetic fields may be
insufficient on their own. We call the additional material, constitutive,
boundary, or microstructural information needed to determine $\mathbf f_{\rm
em}$ for a specified material class and output \emph{closure}.
Equation~\eqref{eq:mechanical_momentum_balance_intro} locates the
electromagnetic load in the mechanical balance but does not, by itself, specify
the material-specific map from the retained electromagnetic state to that load.
Established models provide such closure through three main routes: a
deformation-dependent energy or electromechanical constitutive law; direct
microscopic or multiscale reconstruction of the relevant carriers, supports, and
interfaces; or experimental model validation or inverse calibration for a stated
material, geometry, loading range, and output
\cite{ToupinElasticDielectric1956,%
LandauLifshitzVol8,%
HausMelcher1989,%
Melcher1981,%
McMeekingLandis2005,%
SuoZhaoGreene2008,%
Liu2014Energy,%
DorfmannOgden2017,%
MarshallDayal2014,%
ParkDevelWang2011,%
SunWangNgZhouChan2015,%
WangNgXiaoChan2016,%
Markel2023,%
Reich2017,%
Rickert2023,%
AstrathEtAl2022}.

Prior work provides separate foundations for the present analysis:
species-resolved balances and common/relative kinematics; recipient- and
scale-dependent representations of mechanical force; and micro-to-continuum
treatments that reveal unresolved correlation, lattice, and termination effects
\cite{DeGrootSuttorp1972,%
EringenMaugin1990,%
HausMelcher1989,%
Melcher1981,%
RinaldiBrenner2002,%
BehnkePolleiWebb2023,%
AdmalTadmor2010,%
ClercxBossis1993,%
SunWangNgZhouChan2015,%
WangNgXiaoChan2016,%
WangWangZhangChan2018PRB,%
CuiWangNg2021}. These strands show that successful field propagation, momentum
accounting, or total-force prediction need not determine the local deformation
load \cite{HausMelcher1989,%
RinaldiBrenner2002,%
AdmalTadmor2010,%
MansuripurZakharianWright2013,%
ParkChoiParkWangPark2020,%
Datsyuk2015,%
Markel2023}, whose mechanical consequences are documented in interfacial and
modal settings
\cite{MelcherTaylor1969,VizikaSaville1992,Saville1997,XiEtAl2021}. What is
missing is a single output-conditioned factorization of the carrier-to-continuum
load handoff that distinguishes missing carrier-to-host transmission closure
from insufficient spatial information in the retained electromagnetic state. We
make this distinction explicit through the four-stage construction below, from a
post-stability ion--electron reference model to the continuum load $\mathbf
f_{\rm em}$ in Eq.~\eqref{eq:mechanical_momentum_balance_intro}. To diagnose
retained-state sufficiency separately, transmission must first be fixed or
rendered irrelevant; an initial model may require both closures, while either
issue requires additional closure only if it affects the declared output above
tolerance:
\begin{gather}
    \text{(1) Full microscopic carrier balances}
    \notag\\
    \overset{\scriptstyle\text{kinematic organization}}{\downarrow}
    \notag\\
    \text{(2) Selected carrier ledger and host }H(\mathbf v)
    \notag\\
    \overset{\scriptstyle\text{transmission }\mathcal C_T}{\downarrow}
    \notag\\
    \text{(3) Microscopic host load }\mathbf f_H^{\rm mic}
    \notag\\
    \overset{\scriptstyle\text{continuum retention}}{\downarrow}
    \notag\\
    \text{(4) Retained continuum load }\mathbf f_{\rm em}.
    \label{eq:four_stage_handoff_intro}
\end{gather}
Stage (1) is the full microscopic carrier reference model. The first transition
introduces a chosen, lossless organization of the same carrier motion into
fluctuation, common-motion, and charge-relative roles. Stage (2) thereby
identifies the continuum host $H(\mathbf v)$ as the mechanical recipient and the
relevant carrier Lorentz-force ledger as the electromagnetic load source; how
that load is transmitted to the host remains to be specified.

Stage (2) to stage (3) is the transmission step. The relation $\mathcal C_T$
specifies how the selected carrier load is delivered through binding, anchoring,
or other supports to the continuum host $H(\mathbf v)$, producing the
microscopic host load $\mathbf f_H^{\rm mic}$. We isolate this closure with a
transmission witness: an equal-retained-projection pair with different
admissible support relations produces different host loads.

Stage (3) to stage (4) is the continuum-retention step, which represents
$\mathbf f_H^{\rm mic}$ at the resolution of the mechanical model as $\mathbf
f_{\rm em}$. Projection closure $\mathcal C_P$ denotes the additional relation
or information, if any, required to infer that retained load from the retained
electromagnetic state once transmission, the microscopic host-load law, and
mechanical retention are fixed. We isolate this closure with a projection
witness: after fixing transmission, two admissible microscopic realizations
share the retained electromagnetic state but produce different local mechanical
loads. Together, the four-stage factorization is conditionally exhaustive for
missing closure in this declared load handoff: once the reference model,
selected carrier ledger and receiving host, declared output, and
continuum-retention convention are fixed, any remaining closure need enters
either the stage~(2)-to-stage~(3) transmission map $\mathcal C_T$ or, after
transmission and the microscopic host-load law are fixed, the retained-state
inference $\mathcal C_P$. The two closures are noninterchangeable but not
mutually exclusive: an initial model may require both, and $\mathcal C_P$ can be
tested separately only after $\mathcal C_T$ is fixed or irrelevant. This
exhaustiveness is conditional on the declared material class, mechanical output,
resolution, and target accuracy; deficiencies of the reference model,
constitutive mechanics, or numerical approximation lie outside the closure
classification.

Accordingly, the contribution is the linked, ordered, output-conditioned
factorization and operationalization of these ingredients; novelty is not
claimed for any individual carrier balance, kinematic split, dipole identity,
microstructure-sensitive force effect, or multiscale method. The diagnostic has
four linked elements: a lossless kinematic organization that identifies the
selected carrier ledger and mechanical recipient before closure; the ordered
factorization into $\mathcal C_T$ and $\mathcal C_P$, isolated by
equal-retained-state witnesses; localization of the bulk and interfacial
projection residual, with a matched actual-minus-smooth reconstruction in the
line-dipole benchmark; and an output- and tolerance-dependent audit that states
when further closure is unnecessary and what kind of information is required
when it is not. Together, these elements make a failed state-to-load inference
localizable and identify the type of additional closure information required for
the selected task.

Our diagnostic does not rank or replace established electromagnetic force and
stress expressions, which may be appropriate for their intended balance-law,
momentum-bookkeeping, total-force, or constitutive purposes
\cite{PenfieldHaus1967,%
Zangwill2013,%
PfeiferRMP2007,%
HausMelcher1989,%
Melcher1981,%
EringenMaugin1990}. It asks the narrower question of whether a chosen expression
determines the local mechanical load for the declared receiving system, material
class, output, resolution, and tolerance. If so, no further closure is required
for that task; if not, the framework locates the missing information in
$\mathcal C_T$, $\mathcal C_P$, or both.

Section~\ref{sec:core_mechanism} develops the reference model and identifies the
microscopic load source and continuum mechanical recipient;
Sec.~\ref{sec:retained_projection} defines the retained electromagnetic state
and continuum load and poses the remaining closure question.
Sections~\ref{sec:mechanical_transmission} and \ref{sec:near_field_geometry}
test $\mathcal C_T$ and $\mathcal C_P$, respectively, and
Sec.~\ref{sec:closure_generation} formulates the minimum-closure audit and the
corresponding routes to closure.
\section{Base-Resolution Model and Electromechanical Handoff}
\label{sec:core_mechanism}

Equation~\eqref{eq:mechanical_momentum_balance_intro} requires an
electromagnetic load on the continuum motion $\mathbf v$, whereas microscopic
electrodynamics supplies Lorentz forces on ions and electrons. This section
fixes the microscopic carrier reference model and then adopts a lossless
kinematic organization to distinguish the roles used in the thermodynamic,
continuum-mechanical, and macroscopic-electromagnetic descriptions. The
resulting stage~(2) identifies the selected carrier Lorentz-force ledger as the
load source and $H(\mathbf v)$ as the mechanical recipient; no continuum
retention or load transmission occurs here.

\subsection{Base-Resolution Carrier Model}
\label{subsec:microscopic_ledger}

To define the microscopic source of the handoff, we represent matter at
stage~(1) by two massive charged carrier species,
\begin{equation}
    a\in\{i,e\},
    \qquad
    q_i>0,
    \qquad
    q_e<0,
    \label{eq:base_carrier_species}
\end{equation}
where $a$ is a species index and $i$ and $e$ denote ions and electrons. Charge
densities below carry a species or source label and are distinct from the mass
density $\rho$ in Eq.~\eqref{eq:mechanical_momentum_balance_intro}. Species $a$
has number density $n_a^{\rm mic}$, mass $m_a$, charge $q_a$, and velocity
$\mathbf u_a^{\rm mic}$. Its charge, current, and mechanical-momentum densities
are
\begin{equation}
\begin{aligned}
    \rho_a^{\rm mic}
    &=
    q_a n_a^{\rm mic},
    \\
    \mathbf j_a^{\rm mic}
    &=
    \rho_a^{\rm mic}\mathbf u_a^{\rm mic},
    \\
    \mathbf g_a^{\rm mic}
    &=
    m_a n_a^{\rm mic}\mathbf u_a^{\rm mic}.
\end{aligned}
    \label{eq:base_carrier_densities}
\end{equation}
Charge and mass therefore weight the same carrier motion differently: charge
weights the electromagnetic source terms, whereas mass weights the mechanical
momentum.

The carriers interact with the microscopic electric field $\mathbf e_{\rm mic}$
and magnetic induction $\mathbf b_{\rm mic}$. The Lorentz force density on each
species is
\begin{equation}
\begin{aligned}
    \mathbf f_{{\rm L},a}^{\rm mic}
    &=
    \rho_a^{\rm mic}\mathbf e_{\rm mic}
    +
    \mathbf j_a^{\rm mic}\times\mathbf b_{\rm mic}
    \\
    &=
    q_a n_a^{\rm mic}
    \left(
    \mathbf e_{\rm mic}
    +
    \mathbf u_a^{\rm mic}\times\mathbf b_{\rm mic}
    \right).
\end{aligned}
    \label{eq:microscopic_species_lorentz_force}
\end{equation}
Summing over the two carrier species gives the total microscopic electromagnetic
loading,
\begin{equation}
    \mathbf f_{\rm L}^{\rm mic}
    =
    \sum_{a=i,e}\mathbf f_{{\rm L},a}^{\rm mic}
    =
    \rho_{\rm mic}\mathbf e_{\rm mic}
    +
    \mathbf j_{\rm mic}\times\mathbf b_{\rm mic},
    \label{eq:microscopic_lorentz_force}
\end{equation}
where $\rho_{\rm mic}=\sum_a\rho_a^{\rm mic}$ and $\mathbf j_{\rm
mic}=\sum_a\mathbf j_a^{\rm mic}$.

We use an effective post-stability reference in which stable ionic and
electronic configurations are taken as given. Quantum-scale stabilization is not
modeled explicitly; its effects are absorbed into the admissible configurations
and the effective non-Lorentz constraint/support reaction $\mathbf f_{{\rm
con},a}^{\rm mic}$, which also includes imposed binding or anchoring reactions
\cite{DeGrootSuttorp1972,EringenMaugin1990}. The explicit dynamics are then
massive-carrier mechanics coupled to microscopic Maxwell--Lorentz
electrodynamics \cite{Jackson1999,Zangwill2013}, with species momentum balances
\begin{equation}
    \frac{\partial\mathbf g_a^{\rm mic}}{\partial t}
    +
    \nabla\cdot\mathbf t_{{\rm kin},a}^{\rm mic}
    =
    \mathbf f_{{\rm L},a}^{\rm mic}
    +
    \mathbf f_{{\rm con},a}^{\rm mic},
    \qquad
    a\in\{i,e\}.
    \label{eq:microscopic_species_momentum_balance}
\end{equation}
Here $t$ is time and $\mathbf t_{{\rm kin},a}^{\rm mic}$ is the kinetic
momentum-flux tensor of species $a$, whose divergence accounts for transport of
that species momentum. Their sum gives the base-resolution matter ledger
\begin{equation}
    \frac{\partial\mathbf g_{\rm mech}^{\rm mic}}{\partial t}
    +
    \nabla\cdot\mathbf t_{\rm kin}^{\rm mic}
    =
    \mathbf f_{\rm L}^{\rm mic}
    +
    \mathbf f_{\rm con}^{\rm mic},
    \label{eq:microscopic_closed_balance_force}
\end{equation}
with $\mathbf g_{\rm mech}^{\rm mic}=\sum_a\mathbf g_a^{\rm mic}$, $\mathbf
t_{\rm kin}^{\rm mic}=\sum_a\mathbf t_{{\rm kin},a}^{\rm mic}$, and $\mathbf
f_{\rm con}^{\rm mic}=\sum_a\mathbf f_{{\rm con},a}^{\rm mic}$.
Equations~\eqref{eq:base_carrier_species}%
--\eqref{eq:microscopic_closed_balance_force} therefore specify the complete
microscopic carrier ledger, the common carrier-side basis of the three
multiphysics roles organized below. Connecting this ledger to
Eq.~\eqref{eq:mechanical_momentum_balance_intro} requires identifying both the
continuum coordinate that receives the load and the selected Lorentz-force
contribution that supplies the microscopic source of $\mathbf f_{\rm em}$;
neither identification follows from the ledger alone. Assuming this effective
classical reference is adequate for the selected output and accuracy, we now
introduce this chosen kinematic organization.

\subsection{Kinematic Organization of Carrier Motion}
\label{subsec:carrier_domain_projection}

The base-resolution carrier ledger contains the carrier motion to be organized,
but the species velocities $\mathbf u_a^{\rm mic}$ do not uniquely prescribe
that organization. We therefore adopt three roles: fluctuations enter
thermodynamic moments and kinetic stress, common material motion defines the
selected continuum-mechanical coordinate, and ordered charge-relative motion
contributes to macroscopic current and polarization. Once defined, the
transformation is lossless; no continuum retention or load closure occurs. Write
the microscopic velocity of each species as an ordered velocity $\mathbf U_a$
plus an unordered fluctuation $\mathbf c_a$,
\begin{equation}
    \mathbf u_a^{\rm mic}
    =
    \mathbf U_a
    +
    \mathbf c_a,
    \qquad
    \left\langle
    n_a^{\rm mic}\mathbf c_a
    \right\rangle
    =
    \mathbf0.
    \label{eq:ordered_unordered_carrier_velocity}
\end{equation}
Once $\mathbf U_a$ and $\mathbf c_a$ are defined,
Eq.~\eqref{eq:ordered_unordered_carrier_velocity} is an identity; the
unsubscripted bracket denotes the local carrier-moment average used in the
split, distinct from the spatial-retention average $\langle\cdot\rangle_\ell$
introduced below. The fluctuations remain explicit and continue to enter
thermodynamic variables and kinetic stresses, so no microscopic information has
been removed. For the ordinary nonrelativistic solids and dielectrics considered
here, we take the ionic ordered velocity as the common continuum velocity and
resolve the electron motion relative to it:
\begin{equation}
    \mathbf U_i
    =
    \mathbf v,
    \qquad
    \mathbf U_e
    =
    \mathbf v
    +
    \mathbf w,
    \qquad
    \mathbf w
    =
    \dot{\boldsymbol\xi},
    \label{eq:ion_frame_relative_motion}
\end{equation}
Here $\boldsymbol\xi$ is the ordered electron displacement relative to the ionic
skeleton, $\mathbf w$ is its relative velocity, and the overdot denotes its time
derivative following that skeleton.

Let $\rho_i^{\rm ord}$ and $\rho_e^{\rm ord}$ denote the ionic and electronic
charge densities associated with the ordered sector. Its current is
\begin{equation}
\begin{aligned}
    \mathbf J_{\rm ord}
    &=
    \rho_i^{\rm ord}\mathbf U_i
    +
    \rho_e^{\rm ord}\mathbf U_e
    \\
    &=
    \rho_{\rm ord}\mathbf v
    +
    \rho_e^{\rm ord}\mathbf w,
    \qquad
    \rho_{\rm ord}
    =
    \rho_i^{\rm ord}
    +
    \rho_e^{\rm ord}.
\end{aligned}
    \label{eq:ordered_current_ion_frame}
\end{equation}
Equation~\eqref{eq:ordered_current_ion_frame} makes the electrodynamic role of
the decomposition explicit. For a locally neutral ordered sector, $\rho_{\rm
ord}=0$, so common ion--electron motion produces no net charge current. Ordered
relative motion produces the current, while a persistent relative displacement
$\boldsymbol\xi\neq\mathbf0$ produces charge separation and polarization even
when $\mathbf w=\mathbf0$. If ordered net charge is present, the convection term
$\rho_{\rm ord}\mathbf v$ remains explicitly. Unordered relative motion may
still generate microscopic current and field fluctuations, but it does not enter
$\mathbf J_{\rm ord}$ because its defining local first moment vanishes. These
fluctuations remain in the microscopic state; no spatial retention has yet been
applied.

The corresponding ordered mechanical momentum density is
\begin{equation}
\begin{aligned}
    \mathbf g_{\rm ord}
    &=
    \rho_{m,i}^{\rm ord}\mathbf v
    +
    \rho_{m,e}^{\rm ord}
    \left(
    \mathbf v+
    \mathbf w
    \right)
    \\
    &=
    \rho_m^{\rm ord}\mathbf v
    +
    \rho_{m,e}^{\rm ord}\mathbf w
    \simeq
    \rho_m^{\rm ord}\mathbf v,
\end{aligned}
    \label{eq:ordered_momentum_ion_frame}
\end{equation}
Here $\rho_{m,i}^{\rm ord}$ and $\rho_{m,e}^{\rm ord}$ are the ionic and
electronic mass densities associated with the ordered sector, and $\rho_m^{\rm
ord}=\rho_{m,i}^{\rm ord}+\rho_{m,e}^{\rm ord}$. The final approximation uses
$\rho_{m,e}^{\rm ord}\ll\rho_{m,i}^{\rm ord}$.
Equation~\eqref{eq:ordered_momentum_ion_frame} makes the mechanical role
explicit: the common material momentum is dominated by the ionic skeleton,
although the electron mass remains in the relative-motion momentum. The
superscript $\mathrm{ord}$ labels a kinematic role, not a retained continuum
field; the fluctuation sector remains part of the state, and no spatial
information has yet been removed.

Together, Eqs.~\eqref{eq:ordered_unordered_carrier_velocity} and
\eqref{eq:ion_frame_relative_motion} organize the same microscopic carrier
motion into the three roles used in the present construction,
\begin{equation}
\begin{aligned}
    \left\{
    \mathbf u_i^{\rm mic},
    \mathbf u_e^{\rm mic}
    \right\}
    &\Longleftrightarrow
    \left\{
    \mathbf c_i,
    \mathbf c_e,
    \mathbf v,
    \mathbf w
    \right\},
    \\
    \left\{\mathbf c_i,\mathbf c_e\right\}
    &\longrightarrow
    \text{fluctuation sector},
    \\
    \mathbf v
    &\longrightarrow
    \text{common-motion sector},
    \\
    \left(
    \boldsymbol\xi,
    \mathbf w
    \right)
    &\longrightarrow
    \text{charge-relative sector}.
\end{aligned}
    \label{eq:three_domain_carrier_map}
\end{equation}
Equation~\eqref{eq:three_domain_carrier_map} completes this chosen, lossless
kinematic organization. The common-motion variable $\mathbf v$ identifies the
material coordinate of the receiving host $H(\mathbf v)$, whose continuum
balance is Eq.~\eqref{eq:mechanical_momentum_balance_intro}. The ordered
charge-relative variables identify the carrier charge and current associated
with the selected microscopic Lorentz-force ledger $\mathbf f_{{\rm L},{\rm
sel}}^{\rm mic}$. For each declared comparison, this symbol denotes the
specified carrier and field contribution of the full stage-(1) Lorentz ledger
whose transfer is being audited; in Mechanism~I it is the
prescribed-external-field contribution. This ledger is the microscopic
electromagnetic load source from which $\mathbf f_{\rm em}$ in
Eq.~\eqref{eq:mechanical_momentum_balance_intro} must ultimately be constructed.

Section~II therefore completes the transition from stage~(1) to stage~(2): it
identifies the receiving mechanical host and the microscopic electromagnetic
load source. It has not yet specified how that source loading reaches the host
or how the resulting load is represented at continuum resolution. Section~III
next defines the retained field state and mechanical load. With those
definitions in place, Sec.~IV examines the stage-(2)-to-stage-(3) transmission
$\mathcal C_T$, and Sec.~V examines the stage-(3)-to-stage-(4) inference
$\mathcal C_P$.
\section{Continuum Retention of Fields and Loads}
\label{sec:retained_projection}

Section II organized the microscopic carrier--field system without information
loss. Continuum retention instead maps distinct microstates to the same
macrostate, with each domain retaining different information and encoding the
rest constitutively.

This section defines the needed projections.
Subsection~\ref{subsec:operational_cutoff} separates sources and fields into
retained quantities and complements, establishing electromagnetic equivalence.
Subsection~\ref{subsec:retained_continuum_load} takes $\mathbf f_H^{\rm mic}$ as
given and defines the retained bulk force density and surface traction. These
form the state and load target for comparisons in
Secs.~\ref{sec:mechanical_transmission} and \ref{sec:near_field_geometry}.

\subsection{Electromagnetic Retention and Retained Field Equations}
\label{subsec:operational_cutoff}
\label{subsec:field_equations_survive}

\emph{Microscopic starting point.}
In the effective reference model of Sec.~\ref{sec:core_mechanism}, the
microscopic sources and fields obey
\begin{equation}
\begin{aligned}
    \nabla\cdot\mathbf e_{\rm mic}
    &=
    \frac{\rho_{\rm mic}}{\epsilon_0},
    \\
    \nabla\times\mathbf e_{\rm mic}
    &=
    -\partial_t\mathbf b_{\rm mic},
    \\
    \nabla\cdot\mathbf b_{\rm mic}
    &=
    0,
    \\
    \nabla\times\mathbf b_{\rm mic}
    &=
    \mu_0\mathbf j_{\rm mic}
    +
    \mu_0\epsilon_0\partial_t\mathbf e_{\rm mic}.
\end{aligned}
    \label{eq:microscopic_maxwell_system}
\end{equation}
Here $\epsilon_0$ and $\mu_0$ are the vacuum permittivity and permeability.
Equation~\eqref{eq:microscopic_maxwell_system} is the microscopic field
description before continuum retention. Its solutions contain continuum-scale
variation and microscopic carrier-scale structure, including localized near
fields. The retained macroscopic state instead represents field content at the
declared resolution and accuracy. We define retention below for smooth bulk and
unresolved interfaces; whether omitted structure affects the retained mechanical
load is a separate question.

\emph{Scale-separated retention in smooth bulk.}
Away from boundaries, the microscopic sources and fields contain rapidly varying
components on an atomic or lattice scale $d_{\rm mic}$, whereas the retained
macroscopic fields vary over a much larger resolved scale $L_{\rm EM}$. In the
macroscopic systems considered here, these scales are typically separated by
many orders of magnitude. Writing $k$ for spatial wave number, the corresponding
characteristic wave numbers satisfy $k_{\rm EM}\sim L_{\rm EM}^{-1}\ll k_{\rm
mic}\sim d_{\rm mic}^{-1}$, leaving a wide intermediate range. Macroscopic
retention can consequently be defined using any mesoscopic averaging length
$\ell$, or equivalently cutoff $k_c\sim\ell^{-1}$, within this range:
\begin{equation}
    d_{\rm mic}\ll\ell\ll L_{\rm EM}
    \qquad\Longleftrightarrow\qquad
    k_{\rm EM}\ll k_c\ll k_{\rm mic}.
    \label{eq:spatial_scale_gap}
\end{equation}
Every such averaging scale spans many microscopic cells while remaining too
small to blur the resolved field. Accordingly, varying $\ell$, the cutoff
position, or the precise shape of a reasonable averaging kernel changes the
retained fields only below the target accuracy. This broad range of equivalent
coarse-grainings is the \emph{bulk averaging plateau}; no unique averaging
length or cutoff is required.

On this plateau, a normalized mesoscopic kernel $K_\ell$ defines retention of a
generic microscopic quantity $a_{\rm mic}$ and its residual $\delta a$. With
observation position $\mathbf x$ and integration position $\mathbf r$,
\begin{align}
    a_{\rm ret}(\mathbf x,t) &\equiv \langle a_{\rm mic}\rangle_\ell = \int
K_\ell(\mathbf x-\mathbf r)\,a_{\rm mic}(\mathbf r,t)\,d^3r,
\label{eq:generic_average}\\
    a_{\rm mic} &= a_{\rm ret}+\delta a, \qquad \langle\delta
a\rangle_\ell\simeq0. \label{eq:retained_deleted_split}
\end{align}
The retained electric field $\mathbf E$, magnetic induction $\mathbf B$, charge
density $\rho_{\rm macro}$, and current density $\mathbf J_{\rm macro}$ are
\begin{equation}
\begin{aligned}
    \mathbf E
    &=
    \langle\mathbf e_{\rm mic}\rangle_\ell,
    &
    \mathbf B
    &=
    \langle\mathbf b_{\rm mic}\rangle_\ell,
    \\
    \rho_{\rm macro}
    &=
    \langle\rho_{\rm mic}\rangle_\ell,
    &
    \mathbf J_{\rm macro}
    &=
    \langle\mathbf j_{\rm mic}\rangle_\ell .
\end{aligned}
    \label{eq:bulk_field_retention}
\end{equation}
Mechanism~II tests whether spatial structure omitted from the retained
electromagnetic state can nevertheless contribute to the retained mechanical
load.

\emph{Unresolved interfaces.}
Across a microscopic material interface, the sources and fields vary rapidly
through the transition layer and contain a broad range of spatial wave numbers.
There is therefore no unique local low-$k$/high-$k$ separation and no
position-insensitive averaging plateau. Consequently, an averaging window
crossing the layer samples both phases, and the resulting continuum profile
depends on the kernel, averaging length, window position, and microscopic
termination. The convention adopted here instead replaces the microscopic
transition layer by prescribed bulk profiles on either side, a sharp interface,
and the associated surface sources and jump conditions. For example, a body with
constant bulk polarization $\mathbf P_0$ and sharp polarization profile $\mathbf
P(\mathbf r)=\mathbf P_0\chi_\Omega(\mathbf r)$ carries
\begin{equation}
    -\nabla\cdot
    \left(\mathbf P_0\chi_\Omega\right)
    =
    (\hat{\mathbf n}\cdot\mathbf P_0)
    \delta_{\partial\Omega},
    \label{eq:sharp_interface_surface_source}
\end{equation}
where $\chi_\Omega$ equals one inside the continuum body $\Omega$ and zero
outside, $\hat{\mathbf n}$ is the outward unit normal, and
$\delta_{\partial\Omega}$ is the surface delta distribution. Because the
prescribed profile is discontinuous, it contains high-$k$ content and is not a
purely low-pass field. This content does not represent retained microscopic
detail; it represents the sharp interface and its integrated polarization jump.

At an unresolved interface, $a_{\rm ret}$ is not the convolution in
Eq.~\eqref{eq:generic_average} but the prescribed sharp-interface
representation, and $\delta a\equiv a_{\rm mic}-a_{\rm ret}$ is the omitted
transition-layer correction. Because $a_{\rm ret}$ contains jump-induced
high-$k$ content, this is not a clean low-$k$/high-$k$ split; $\langle\delta
a\rangle_\ell\simeq0$ is therefore not imposed across the layer. Under scale
separation, the sharp model reproduces the resolved exterior fields and
continuum jumps, but not the pointwise transition-layer field.

\emph{Maxwell form after retention.}
For a fixed translation-invariant, time-independent kernel and a generic field
$a$,
\[
    \langle\nabla a\rangle_\ell
    =
    \nabla\langle a\rangle_\ell,
    \qquad
    \langle\partial_t a\rangle_\ell
    =
    \partial_t\langle a\rangle_\ell.
\]
Averaging Eq.~\eqref{eq:microscopic_maxwell_system} therefore gives
\begin{equation}
\begin{aligned}
    \nabla\cdot\mathbf E
    &=
    \frac{\rho_{\rm macro}}{\epsilon_0},
    \\
    \nabla\times\mathbf E
    &=
    -\partial_t\mathbf B,
    \\
    \nabla\cdot\mathbf B
    &=
    0,
    \\
    \nabla\times\mathbf B
    &=
    \mu_0\mathbf J_{\rm macro}
    +
    \mu_0\epsilon_0\partial_t\mathbf E .
\end{aligned}
    \label{eq:retained_maxwell_system}
\end{equation}
Linearity and derivative commutation preserve the Maxwell form in smooth bulk.
This does not require a linear material closure; constitutive relations and
boundary data are still needed to complete the retained problem.

To connect the retained sources with the conventional material fields used
below, consider a selected neutral source subset whose microscopic charge
separation and current circulation may be represented by
\begin{equation}
    \rho_{\mathrm{rep}}
    =
    -\nabla\cdot\mathbf p_{\rm mic},
    \qquad
    \mathbf j_{\mathrm{rep}}
    =
    \partial_t\mathbf p_{\rm mic}
    +
    \nabla\times\mathbf m_{\rm mic}.
    \label{eq:micro_source_representatives}
\end{equation}
Here $\rho_{\rm rep}$ and $\mathbf j_{\rm rep}$ are the charge and current
densities of the selected subset; $\mathbf p_{\rm mic}$ and $\mathbf m_{\rm
mic}$ are its microscopic polarization and magnetization representatives. These
are source-bookkeeping fields, not additional substances or a mechanical host.
Their averages define the retained polarization $\mathbf P=\langle\mathbf p_{\rm
mic}\rangle_\ell$ and magnetization $\mathbf M=\langle\mathbf m_{\rm
mic}\rangle_\ell$. With electric displacement $\mathbf D=\epsilon_0\mathbf
E+\mathbf P$ and magnetic field intensity $\mathbf H=\mathbf B/\mu_0-\mathbf M$,
and with the remaining sources classified separately,
Eq.~\eqref{eq:retained_maxwell_system} can be written in the familiar
macroscopic $\mathbf D,\mathbf H$ form.

For the equal-state comparisons below, we collect the retained electromagnetic
variables of a microscopic realization $x$ as
\begin{equation}
    \mathbf S_{\rm EM}(x)
    =
    \left(
    \mathbf E,
    \mathbf P,
    \mathbf D,
    \mathbf B,
    \mathbf H,
    \mathbf M
    \right).
    \label{eq:retained_em_state_definition}
\end{equation}
This tuple is deliberately redundant: its entries need not be independent. In
smooth bulk, two microscopic realizations are electromagnetically equivalent at
the declared resolution when they have the same retained state. Their
complements may still contain different microscopic charge geometry, registry,
currents, and near fields. In particular, different microscopic complements
$\delta\mathbf p^{(1)}$ and $\delta\mathbf p^{(2)}$, defined by $\delta\mathbf
p=\mathbf p_{\rm mic}-\mathbf P$, can accompany the same $\mathbf P$ and hence
the same retained source footprint $-\nabla\cdot\mathbf P$. At an unresolved
interface, equality instead means that the realizations share the prescribed
bulk profiles and Maxwell boundary problem, not the same microscopic transition
layer.

The retained Maxwell problem thus describes slowly varying fields in smooth bulk
and the resolved fields and jumps associated with prescribed sharp interfaces.
It omits microscopic near fields and transition-layer structure that are
unnecessary for the declared field accuracy. It therefore establishes
electromagnetic equivalence, not mechanical-load equivalence: it does not
determine carrier topology, binding or anchoring, or how microscopic loading
reaches the continuum body. The next subsection defines the retained mechanical
load and poses whether the electromagnetic state determines it.

\subsection{Retained Continuum Load and Closure Question}
\label{subsec:retained_continuum_load}

To prepare the two later comparisons, we first define the continuum-retention
step from stage~(3) to stage~(4). Let $\mathbf f_H^{\rm mic}$ denote the
microscopic load delivered to the receiving host $H(\mathbf v)$:
\begin{equation}
    \mathbf f_H^{\rm mic}
    \quad\xrightarrow{\;\text{continuum retention}\;}\quad
    \mathbf f_{\rm em}.
    \label{eq:microscopic_host_load_retention}
\end{equation}
Unlike electromagnetic field retention, mechanical retention is set by the
selected mechanical output. In smooth bulk, $\mathbf f_H^{\rm mic}$ contains
variations on the atomic or lattice scale $d_{\rm mic}$, whereas the retained
deformation varies over a much larger scale $L_{\rm mech}$. Force structure
outside the retained mechanical band may be filtered out when it does not change
that output above the target accuracy. If $d_{\rm mic}\ll\ell_{\rm mech}\ll
L_{\rm mech}$, averaging over many microscopic cells gives a stable bulk load.
At a microscopic interface, the averaging window instead mixes both phases and
the terminating force layer, so no unique local plateau need exist. We therefore
retain
\begin{equation}
\begin{aligned}
    \mathbf f_{\rm em}^{\rm bulk}
    &\simeq
    \langle\mathbf f_H^{\rm mic}\rangle_{\ell_{\rm mech}}
    &&\text{in smooth bulk},
    \\
    \mathbf t_{\rm em}
    &\simeq
    \int_{\text{unresolved layer}}
    \mathbf f_H^{\rm mic}\,dn
    &&\text{at a sharp interface}.
\end{aligned}
    \label{eq:retained_continuum_load_definition}
\end{equation}
Here $n$ is distance normal to the interface; $\mathbf f_{\rm em}^{\rm bulk}$ is
force per unit volume and $\mathbf t_{\rm em}$ is force per unit area. The first
line removes fine bulk oscillations under this output criterion. At an
interface, the detailed normal profile is convention-dependent, but its integral
is retained as the surface traction representing the resolved action of the
force layer. The continuum input is therefore the pair $(\mathbf f_{\rm em}^{\rm
bulk},\mathbf t_{\rm em})$.

Equation~\eqref{eq:retained_continuum_load_definition} defines the retained
continuum load once $\mathbf f_H^{\rm mic}$ is known.
Section~\ref{sec:mechanical_transmission} first examines the preceding
stage~(2)-to-stage~(3) transmission step. Section~\ref{sec:near_field_geometry}
then uses a controlled example to test whether the retained electromagnetic
state determines the stage~(3)-to-stage~(4) load.
\section{Mechanism I: Carrier-to-Host Transmission}
\label{sec:mechanical_transmission}

Section~\ref{sec:core_mechanism} identified the two microscopic participants in
the electromechanical handoff: the selected ionic and electronic carriers on
which the Lorentz forces act, and the mechanical host $H(\mathbf v)$ that must
receive their load. Section~\ref{sec:retained_projection} then defined how the
resulting host load is retained at continuum resolution. What remains
undetermined is the prior transmission from carriers to host. Does the
microscopic carrier loading act directly on the selected host coordinate, or is
it redistributed by binding, anchoring, or other supports before reaching that
coordinate? This question arises before continuum retention. We therefore
isolate the stage~(2)-to-stage~(3) transmission step for the incremental load
produced by a prescribed external field:
\begin{equation}
    \underbrace{
    \mathbf f_{{\rm L},{\rm sel}}^{\rm mic}
    }_{\substack{\text{stage~(2):}\\\text{carrier loading}}}
    \xrightarrow{\;\mathcal C_T\;}
    \underbrace{\mathbf f_H^{\rm mic}}_{\text{stage~(3)}}
    \xrightarrow{\;\text{continuum retention}\;}
    \underbrace{\mathbf f_{\rm em}}_{\text{stage~(4)}}.
    \label{eq:mechanism1_local_handoff}
\end{equation}
In this section, $\mathbf e_{\rm ext}$ and $\mathbf b_{\rm ext}$ denote
prescribed external electric and magnetic fields, and $\mathbf E_{\rm ext}$
denotes the retained electric field. The shorter $\mathbf f_{\rm L}^{\rm mic}$
refers here to the selected external-field contribution. We first establish two
carrier-to-host transmission rules and then apply them to a controlled pair with
the same retained projection of the applied-field carrier loading.

\begin{figure}[!t]
    \centering
    \includegraphics[width=\columnwidth]{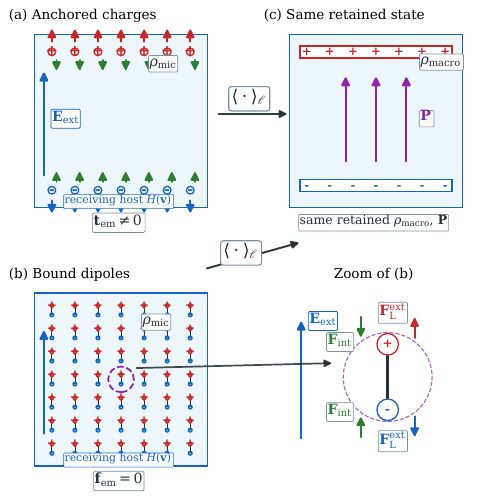}
    \caption[Same retained electromagnetic projection, different carrier-to-host
transmission.]{Carrier-to-host transmission at fixed retained electromagnetic
state. The light-blue region is the receiving host $H(\mathbf v)$; red/blue
force arrows show the external-field Lorentz force $\mathbf F_{\rm L}^{\rm ext}$
on each carrier, and green arrows show support or binding reactions $\mathbf
F_{\rm int}$ on the carriers. \textbf{(a)} Individual anchors transmit charge
forces locally. \textbf{(b)} A bound constituent carries the endpoint term
internally, so its translational coordinate receives only the dipole resultant.
\textbf{(c)} Electromagnetic retention maps the different charge patterns to the
same $\rho_{\rm macro}$, $\mathbf P$, and prescribed external field, and hence
to the same retained applied-field Lorentz projection. The transmission rules
act before mechanical retention and give different host loads.}
    \label{fig:microstructure_blindness_forces}
\end{figure}

\subsection{Two Transmission Rules: Anchored Charges and Bound Dipoles}
\label{subsec:bound_anchored_example}

\noindent\textit{Direct-transfer reference.}
Panel~\ref{fig:microstructure_blindness_forces}(a) represents separated charges
immobilized at material surfaces or interfaces, as in a charged electret. Each
charge is tied directly to the selected host $H(\mathbf v)$ at its anchor. In
the quasistatic limit, the anchor reaction transmits the complete microscopic
charge-force density locally:
\begin{equation}
    \mathbf f_{H,{\rm anchored}}^{\rm mic}
    =
    \mathbf f_{\rm L}^{\rm mic}
    =
    \rho_{\rm mic}\mathbf e_{\rm ext}.
    \label{eq:anchored_microscopic_host_load}
\end{equation}
Thus, in this anchored realization, the stage~(2)-to-stage~(3) map is direct:
the complete Lorentz-force ledger is transmitted to $H(\mathbf v)$. We next
contrast this rule with a mechanically bound dipole, for which the selected host
coordinate receives only the dipole resultant.

\noindent\textit{Bound-dipole contrast.}
Panel~\ref{fig:microstructure_blindness_forces}(b) represents localized dipoles
whose positive and negative endpoints belong to one mechanically bound
constituent. Writing their neutral microscopic charge distribution as $\rho_{\rm
mic}=-\nabla\cdot\mathbf p_{\rm mic}$, a product rule decomposes the same
selected carrier ledger as
\begin{equation}
\begin{aligned}
    \mathbf f_{\rm L}^{\rm mic}
    &=
    \rho_{\rm mic}\mathbf e_{\rm ext}
    \\
    &=
    (\mathbf p_{\rm mic}\cdot\nabla)
    \mathbf e_{\rm ext}
    \\
    &\quad
    -
    \nabla\cdot
    \left(
    \mathbf e_{\rm ext}
    \otimes
    \mathbf p_{\rm mic}
    \right).
\end{aligned}
    \label{eq:microscopic_charge_dipole_identity}
\end{equation}
The symbol $\otimes$ denotes a dyadic product, with $(\mathbf u\otimes\mathbf
z)_{ij}=u_i z_j$ and $(\nabla\cdot\mathbf T)_i=\partial_j T_{ij}$ for Cartesian
components (summation over $j$). The product-rule split separates two mechanical
actions. The first term is the net force on the bound constituent and is
conjugate to translation of the dipole as a whole. Barnett and Loudon show that
the dipole form tracks the constituent's center-of-mass force, whereas the
charge-resolved form retains the forces on its separated charges
\cite{Barnett2006}. The divergence term can therefore resolve endpoint forces
and internal loading. In the mechanical interpretation adopted here, that
internal loading is conjugate to dipole separation or strain. The identity alone
does not determine which part loads the selected continuum coordinate; that
allocation is supplied by the transmission rule.

Under the bound-translational closure adopted here, each dipole is treated as
one material unit, and its internal separation is not retained as an independent
mechanical coordinate. The load delivered to $H(\mathbf v)$ is therefore only
the dipole resultant:
\begin{equation}
    \mathbf f_{H,{\rm bound}}^{\rm mic}
    =
    (\mathbf p_{\rm mic}\cdot\nabla)
    \mathbf e_{\rm ext}.
    \label{eq:bound_dipole_microscopic_host_load}
\end{equation}
Equations~\eqref{eq:microscopic_charge_dipole_identity} and
\eqref{eq:bound_dipole_microscopic_host_load} make the central distinction
explicit: under the bound-translational closure, $H(\mathbf v)$ receives only
the net force on each dipole, not the complete endpoint-force ledger. Thus the
microscopic Lorentz-force density need not coincide with the load assigned to
the selected host coordinate even before continuum retention.

\subsection{Controlled Result: Equal Retained Lorentz Projection, Different Host
Loads}
\label{subsec:mechanism1_retained_consequence}

To expose the role of $\mathcal C_T$, we compare two microscopic realizations
with the same retained electromagnetic state but different carrier-to-host
organization. Panels~\ref{fig:microstructure_blindness_forces}(a) and (b) show
their distinct charge patterns: anchored charges lie at material surfaces,
whereas the bound realization resolves dipole endpoints throughout the body.
Under the retention defined in Sec.~\ref{subsec:operational_cutoff}, the rapidly
varying dipole-lattice charge belongs to the microscopic complement; both
realizations reduce to the same $\mathbf P$, $\rho_{\rm
macro}=-\nabla\cdot\mathbf P$, and hence $\mathbf S_{\rm EM}$ shown in
panel~(c). The comparison is therefore controlled at retained, not microscopic,
resolution.

To isolate the effect of carrier anchoring, this example considers only the
Lorentz-force contribution from the same spatially uniform prescribed external
field in both realizations. Internal self- and near-field forces may also affect
the body, but they lie outside this controlled comparison. The microscopic
charge patterns, and hence the pointwise external-field forces, remain
different; because the prescribed field is uniform, their retained projections
nevertheless coincide:
\begin{equation}
\begin{aligned}
    \left\langle\rho_{{\rm mic},{\rm anchored}}\right\rangle_\ell
    &=
    \left\langle\rho_{{\rm mic},{\rm bound}}\right\rangle_\ell
    =
    \rho_{\rm macro},
    \\
    \left\langle\mathbf f_{{\rm L},{\rm anchored}}^{\rm mic}\right\rangle_\ell
    &=
    \left\langle\mathbf f_{{\rm L},{\rm bound}}^{\rm mic}\right\rangle_\ell
    =
    \rho_{\rm macro}\mathbf E_{\rm ext}.
\end{aligned}
    \label{eq:mechanism1_equal_projected_lorentz_loading}
\end{equation}
Thus, if transmission were direct in both realizations, the common
continuum-retention rule would give the same host load $\rho_{\rm macro}\mathbf
E_{\rm ext}$.

Instead, $\mathcal C_T$ acts on the microscopic force pattern before retention.
For the uniform field, Eq.~\eqref{eq:bound_dipole_microscopic_host_load} gives
$\mathbf f_{H,{\rm bound}}^{\rm mic}=\mathbf0$, whereas the anchored realization
transmits the complete charge-force distribution. Retaining these host loads
gives
\begin{equation}
\begin{aligned}
    \mathbf f_{\rm em}^{\rm anchored}
    &=
    \rho_{\rm macro}\mathbf E_{\rm ext}
    =
    -
    (\nabla\cdot\mathbf P)
    \mathbf E_{\rm ext},
    \\
    \mathbf f_{\rm em}^{\rm bound}
    &=
    \mathbf0.
\end{aligned}
    \label{eq:mechanism1_retained_loads}
\end{equation}
Figure~\ref{fig:microstructure_blindness_forces} makes the distinction local.
The anchors in panel~(a) pass separated surface forces to $H(\mathbf v)$,
whereas the endpoint forces in panel~(b) close within each dipole; internal
dipole stress remains, but the selected translational coordinate receives no
load. Denoting these realizations by $x_{\rm anchored}$ and $x_{\rm bound}$, the
witness is therefore
\begin{equation}
\boxed{
\begin{aligned}
    \mathbf S_{\rm EM}(x_{\rm anchored})
    &=
    \mathbf S_{\rm EM}(x_{\rm bound})
    =
    \mathbf S_{\rm EM},
    \\
    \left\langle
    \mathbf f_{{\rm L},{\rm anchored}}^{\rm mic}
    \right\rangle_{\ell}
    &=
    \left\langle
    \mathbf f_{{\rm L},{\rm bound}}^{\rm mic}
    \right\rangle_{\ell},
    \\
    \mathcal C_T^{\rm anchored}
    &\ne
    \mathcal C_T^{\rm bound},
    \\
    \mathbf f_{\rm em}^{\rm anchored}
    &\ne
    \mathbf f_{\rm em}^{\rm bound}.
\end{aligned}
}
    \label{eq:mechanism1_same_state_nonunique_load}
\end{equation}
Equation~\eqref{eq:mechanism1_same_state_nonunique_load} shows that, with the
host coordinate and retention rule fixed, the same $\mathbf S_{\rm EM}$ and
retained Lorentz projection can yield different local host loads. The missing
information is how microscopic carrier forces reach the host: anchors transmit
them, whereas bound constituents close them internally. This is a $\mathcal
C_T$, not a $\mathcal C_P$, closure; specifying the relevant transmission
topology and support law closes this step.

\subsection{Further Transmission Limits}
\label{subsec:transmission_limits}

The controlled electric witness above showed that the microscopic Lorentz-force
ledger need not equal the load transmitted to the selected continuum coordinate.
We now consider two further limits---relaxed conduction and bound orbital
currents---to show that this distinction is not specific to anchored charges or
electric dipoles. These are scope illustrations, not additional nonclosure
witnesses.

\noindent\textit{Relaxed conduction.}
Conduction carriers are mobile rather than individually anchored, but
collisions, contacts, and supports transfer their momentum to the mechanical
host. When carrier momentum storage and transport are negligible on the
mechanical time scale, the host load approaches the quasistatic direct-transfer
limit
\begin{equation}
    \mathbf f_{H,c}
    \simeq
    \mathbf f_{{\rm L},c}
    =
    \rho_c\mathbf e_{\rm ext}
    +
    \mathbf j_c\times\mathbf b_{\rm ext}.
    \label{eq:conductor_direct_transfer_limit}
\end{equation}
The subscript $c$ labels conduction carriers: $\rho_c$ and $\mathbf j_c$ are
their charge and current densities, $\mathbf f_{{\rm L},c}$ is their
external-field Lorentz-force density, and $\mathbf f_{H,c}$ is the force density
they deliver to the host; microscopic labels are suppressed in this
illustration. This direct-transfer limit is conditional: free-carrier status
alone need not determine $\mathcal C_T$ when carrier momentum storage or
transport, contact exchange, pressure, scattering, or drag materially affects
transfer to the host.

\noindent\textit{Bound orbital current.}
A localized orbital-current dipole provides the magnetic counterpart of the
bound electric dipole. Writing $\mathbf j_{\rm orb}^{\rm
mic}=\nabla\times\mathbf m_{\rm mic}$, its Lorentz density in a smooth
magnetostatic external field with $\nabla\times\mathbf b_{\rm ext}=\mathbf0$ in
the dipole region obeys
\begin{equation}
\begin{aligned}
    \mathbf j_{\rm orb}^{\rm mic}
    \times
    \mathbf b_{\rm ext}
    &=
    (\mathbf m_{\rm mic}\cdot\nabla)
    \mathbf b_{\rm ext}
    \\
    &\quad
    +
    \nabla\cdot
    \left[
        \mathbf m_{\rm mic}\otimes\mathbf b_{\rm ext}
        -
        (\mathbf m_{\rm mic}\cdot\mathbf b_{\rm ext})\mathbf I
    \right].
\end{aligned}
    \label{eq:orbital_current_force_identity}
\end{equation}
Here $\mathbf I$ is the identity tensor. This is the magnetic analogue of
Eq.~\eqref{eq:microscopic_charge_dipole_identity}
\cite{AnghinoniPartanenAstrath2023}. The first term gives the net translational
force on the bound loop, while the divergence term records the pointwise
Lorentz-force distribution around it. A rigid bound loop transmits only the net
force and torque to its retained rigid-body coordinates, rather than the
complete pointwise carrier ledger.

Together, these limits show that carrier type alone does not determine the
continuum load. Direct anchoring or sufficiently relaxed conduction can approach
local transfer, whereas bound electric or orbital magnetic dipoles transmit only
the generalized loads acting on their retained mechanical modes. These are
alternative realizations of $\mathcal C_T$, not new nonclosure mechanisms.
Having isolated the transmission question, Sec.~\ref{sec:near_field_geometry}
fixes $\mathcal C_T$ and asks whether deleted microscopic field structure can
still change the selected retained load---the $\mathcal C_P$ question.
\section{Mechanism II: Near-Field Projection Loss}
\label{sec:near_field_geometry}

Mechanism~II isolates $\mathcal C_P$, the second closure question in the
four-stage handoff. With carrier-to-host transmission $\mathcal C_T$ fixed, it
asks whether the retained electromagnetic state $\mathbf S_{\rm EM}$ contains
enough information to infer the stage~(4) load from a specified stage~(3)
host-load law. We first identify a closed limit in which retained fields are
sufficient and then turn to the unresolved-field case tested by the boundary
witness.

For every representative considered below, we fix the same microscopic host-load
law,
\begin{equation}
    \mathbf f_H^{\rm mic}
    =
    (\mathbf p_{\rm mic}\cdot\nabla)\mathbf e_{\rm mic}.
    \label{eq:mechanism2_fixed_bound_host_load}
\end{equation}
Here $\mathbf e_{\rm mic}$ is the regular field acting on the target
constituent: the target's own singular self-field is omitted, whereas prescribed
fields and the fields of all other constituents, including the body's collective
polarization field, are included.
Equation~\eqref{eq:mechanism2_fixed_bound_host_load} fixes the stage~(3) load
after transmission. Equation~\eqref{eq:retained_continuum_load_definition}
defines the stage~(4) target: its mesoscopic average gives the retained bulk
force density in smooth bulk, while its integral through an unresolved
transition layer gives the corresponding sharp-interface traction. The $\mathcal
C_P$ question is whether that retained load can be evaluated from $\mathbf
S_{\rm EM}$ without reconstructing the microscopic source and field.

\subsection{Closed Smooth-External-Field Limit}
\label{subsec:closed_smooth_external_field}

We begin with the simplest case: the load density generated in a representative
element of the bound material by a long-wavelength external field. The
microscopic moments are held fixed during the loading increment, and the applied
field is smooth across their microscopic support:
\begin{equation}
\begin{aligned}
    \mathbf f_{\rm em,ext}^{\rm bulk}
    &\simeq
    \left\langle
        (\mathbf p_{\rm mic}\cdot\nabla)\mathbf e_{\rm ext}
    \right\rangle_{\ell_{\rm mech}}
    \\
    &=
    \left\langle
        (\mathbf P\cdot\nabla)\mathbf E_{\rm ext}
    \right\rangle_{\ell_{\rm mech}}
    +
    \left\langle
        (\delta\mathbf p\cdot\nabla)\mathbf E_{\rm ext}
    \right\rangle_{\ell_{\rm mech}}
    \\
    &\simeq
    (\mathbf P\cdot\nabla)\mathbf E_{\rm ext},
    \qquad
    \delta\mathbf e_{\rm ext}=\mathbf 0 .
\end{aligned}
    \label{eq:fixed_polarization_smooth_external_decision}
\end{equation}
Here $\mathbf f_{\rm em,ext}^{\rm bulk}$ is the retained bulk load from the
external field and $\delta\mathbf e_{\rm ext}=\mathbf e_{\rm ext}-\mathbf E_{\rm
ext}$ is its microscopic field complement. The last step uses a compatible
smooth-bulk averaging plateau for $\ell_{\rm mech}$: $\nabla\mathbf E_{\rm ext}$
varies negligibly across the averaging window and $\langle\delta\mathbf
p\rangle_{\ell_{\rm mech}}\simeq\mathbf0$. Thus the field-first expression gives
the retained bulk load from this contribution, and no $\mathcal C_P$ data or
near-field reconstruction is required. If $\mathbf E_{\rm ext}$ is spatially
uniform, this translational dipole load vanishes. The same reasoning applies to
a fixed magnetic moment in a field smooth across its microscopic support once
the magnetic transmission rule is specified.

\subsection{Projection Residual for Unresolved Fields}
\label{subsec:projection_residual_unresolved}

Equation~\eqref{eq:fixed_polarization_smooth_external_decision} established the
smooth-field limit: retaining Eq.~\eqref{eq:mechanism2_fixed_bound_host_load}
gives $(\mathbf P\cdot\nabla)\mathbf E_{\rm ext}$. We now test whether the same
field-first replacement holds for the regular field, including the body's
collective self-field and unresolved interconstituent near-field structure. If
so, the sharp-profile candidate is
\begin{equation}
\begin{aligned}
    \mathbf f_{\rm em}^{\rm bulk}
    &\stackrel{?}{=}
    (\mathbf P\cdot\nabla)\mathbf E,
    \\
    \mathbf t_{\rm em}
    &\stackrel{?}{=}
    \mathbf t_{\rm fld},
    \\
    \mathbf t_{\rm fld}
    &=
    \frac{1}{2\epsilon_0}
    (\hat{\mathbf n}\cdot\mathbf P_0)^2
    \hat{\mathbf n}
    \qquad\text{on }\partial\Omega .
\end{aligned}
    \label{eq:field_first_sharp_profile_candidate}
\end{equation}
Here $\mathbf t_{\rm fld}$ is the self-field reference implied by the
field-first construction, not the complete retained traction. The normal Maxwell
traction underlying this reference is standard
\cite{Stratton1941,LandauLifshitzVol8,Jackson1999,Zangwill2013}. Writing
$\mathbf E_{\rm self}$ for the smooth polarization self-field, this reference is
obtained by resolving the polarization--vacuum transition, integrating $(\mathbf
P\cdot\nabla)\mathbf E_{\rm self}$ across that layer, and taking the
sharp-interface limit; for $\mathbf P=\mathbf P_0\chi_\Omega$, this gives the
expression above. We now test whether applying
Eq.~\eqref{eq:retained_continuum_load_definition} to
Eq.~\eqref{eq:mechanism2_fixed_bound_host_load} reproduces
Eq.~\eqref{eq:field_first_sharp_profile_candidate} or leaves an additional bulk
or boundary projection residual.

Using $\mathbf p_{\rm mic}=\mathbf P+\delta\mathbf p$ and $\mathbf e_{\rm
mic}=\mathbf E+\delta\mathbf e$, the fixed microscopic law becomes
\begin{equation}
\begin{aligned}
    \mathbf f_H^{\rm mic}
    &=
    (\mathbf P\cdot\nabla)\mathbf E
    +
    \mathbf r^{\rm mic},
    \\
    \mathbf r^{\rm mic}
    &\equiv
    (\mathbf P\cdot\nabla)\delta\mathbf e
    +
    (\delta\mathbf p\cdot\nabla)\mathbf E
    +
    (\delta\mathbf p\cdot\nabla)\delta\mathbf e .
\end{aligned}
    \label{eq:boundary_mixed_correlation_terms}
\end{equation}
The vector $\mathbf r^{\rm mic}$ is the microscopic force-density residual
relative to the field-first term.
Equation~\eqref{eq:boundary_mixed_correlation_terms} is still a microscopic
statement. Applying Eq.~\eqref{eq:retained_continuum_load_definition} gives,
relative to the field-first candidate in
Eq.~\eqref{eq:field_first_sharp_profile_candidate},
\begin{equation}
\begin{aligned}
    \mathbf f_{\rm em}^{\rm bulk}
    &\simeq
    (\mathbf P\cdot\nabla)\mathbf E
    +
    \Delta\mathbf f_{\rm bulk},
    \\
    \Delta\mathbf f_{\rm bulk}
    &\equiv
    \left\langle\mathbf r^{\rm mic}\right\rangle_{\ell_{\rm mech}},
    \\
    \mathbf t_{\rm em}
    &\simeq
    \mathbf t_{\rm fld}
    +
    \Delta\mathbf t_{\partial\Omega},
    \\
    \Delta\mathbf t_{\partial\Omega}
    &\equiv
    \int_{\text{unresolved layer}}
        \mathbf r^{\rm mic}
    \,dn .
\end{aligned}
    \label{eq:full_boundary_projection_residual}
\end{equation}
In smooth bulk, under the scale separation and on the averaging plateau
established in Sec.~\ref{subsec:operational_cutoff}, the mixed low--high terms
average away,
\begin{equation*}
\left\langle
    (\mathbf P\cdot\nabla)\delta\mathbf e
\right\rangle_{\ell_{\rm mech}}
\simeq 0,
\qquad
\left\langle
    (\delta\mathbf p\cdot\nabla)\mathbf E
\right\rangle_{\ell_{\rm mech}}
\simeq 0.
\end{equation*}
The high--high correlation need not vanish, however, because its product can
contain a retained low-frequency component. Hence
\begin{equation*}
    \Delta\mathbf f_{\rm bulk}
    \simeq
    \left\langle
        (\delta\mathbf p\cdot\nabla)\delta\mathbf e
    \right\rangle_{\ell_{\rm mech}}
\end{equation*}
can remain nonzero even on the smooth-bulk averaging plateau.

At a sharp interface, however, the position-insensitive averaging plateau
described in Sec.~\ref{subsec:operational_cutoff} generally does not exist. Even
the mixed low--high terms in Eq.~\eqref{eq:boundary_mixed_correlation_terms} can
therefore survive the unresolved-layer integral in
Eq.~\eqref{eq:retained_continuum_load_definition}. The field-first expressions
consequently provide a candidate bulk load and a retained self-field reference
traction, but not the complete continuum load in general.

Microstructure-dependent near-boundary fields, surface energetics, and loading
are well established in particle-resolved and atomistically informed multiscale
descriptions \cite{ClercxBossis1993,ParkDevelWang2011,WangNgXiaoChan2016}.
Enriched Helmholtz formulations represent such dependence through
electrostrictive or magnetostrictive coefficients
\cite{SunWangNgZhouChan2015,WangWangZhangChan2018PRB,CuiWangNg2021}. These
approaches show that microscopic structure can enter the continuum load through
explicit multiresolution reconstruction, surface-energy variations, or enriched
constitutive data.

\begin{figure*}[!t]
    \centering
    \includegraphics[width=\textwidth]{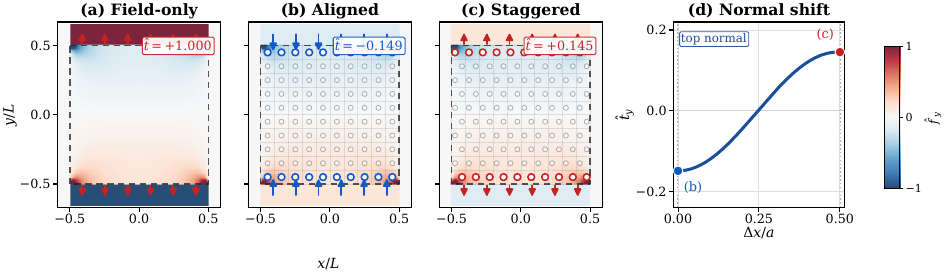}
\caption[Controlled Mechanism-II boundary witness.]{Controlled
stage~(3)-to-stage~(4) localization witness within the matched line-dipole
benchmark, at fixed $\mathbf S_{\rm EM}$ and $\mathcal C_T$. Panels
\textbf{(a)--(c)} use macroscopic coordinates $x/L$ and $y/L$, where $L$ is the
body width. The dipole markers schematically indicate the local registry and are
not to scale; they do not represent the number of dipoles in the body or the
cavity size. The endpoint corrections in panels \textbf{(b,c)} are the $N=15$
matched-cavity estimates, with larger-window checks in
Appendix~\ref{app:boundary_cavity_method}. Panel \textbf{(d)} is an
endpoint-anchored local-neighborhood trace versus the relative lateral row shift
$\Delta x/a$. \textbf{(a)} The common field-first continuum force density gives
the tensile normalized top-traction resultant $\hat t=+1.00$. \textbf{(b)}
Restoring the aligned neighborhood gives $\hat t\simeq-0.149$. \textbf{(c)}
Restoring the row-staggered neighborhood gives $\hat t\simeq+0.145$.
\textbf{(d)} The trace illustrates continuous registry sensitivity; intermediate
values are not full cavity reconstructions. The retained state and transmission
remain fixed. The numerical values characterize this benchmark; the controlled
conclusion is the top-traction difference under equal retained data. The color
scale is $\hat f_y=h_{\rm vis}f_y^{\rm vis}/t_{\rm fld}$, where $f_y^{\rm vis}$
is the displayed $y$-directed force density and $h_{\rm vis}=0.15L$ is the
display-layer thickness used to spread each surface traction for visualization.
It is not a physical interface thickness. The ordinate $\hat t_y$ in
\textbf{(d)} is the normalized top traction $\hat t$ of
Eq.~\eqref{eq:normalized_boundary_traction}. Computational assistance is
disclosed in Appendix~\ref{app:boundary_cavity_method}.}
    \label{fig:macroscopic_comparison}
\end{figure*}

Our purpose here is narrower and complementary:
Eqs.~\eqref{eq:boundary_mixed_correlation_terms} and
\eqref{eq:full_boundary_projection_residual} locate where this information is
lost in the stage~(3)-to-stage~(4) handoff. Retaining $\mathbf P$ and $\mathbf
E$ separately deletes $\delta\mathbf p$ and $\delta\mathbf e$ before the
microscopic source--field product is formed. The terms thereby omitted from the
field-first expression can nevertheless survive continuum retention as a bulk
load or boundary traction. This mechanically retained projection residual, or an
output-equivalent representation of it, is what projection closure $\mathcal
C_P$ must represent. The next subsection and
Fig.~\ref{fig:macroscopic_comparison} make this need explicit through a
controlled comparison of two boundary realizations with the same retained state
and transmission closure but different retained tractions.

\subsection{Controlled Equal-State Boundary Witness}

To isolate $\mathcal C_P$, we construct aligned and staggered realizations with
the same retained electromagnetic state $\mathbf S_{\rm EM}$, in particular the
same $\mathbf P$ and $\mathbf E$, and the same transmission closure $\mathcal
C_T$, but different deleted microscopic registry and its boundary termination.
The continuum body, electromagnetic boundary data, mechanical resolution,
host-load law in Eq.~\eqref{eq:mechanism2_fixed_bound_host_load}, and
sharp-interface convention are also fixed. If the field-first candidate in
Eq.~\eqref{eq:field_first_sharp_profile_candidate} were complete, these equal
retained data would imply equal continuum loads. We show instead that the
retained boundary corrections, and hence the tractions, differ.

Each two-dimensional constituent $i$ is a line dipole $\mathbf
p_i=p_0\hat{\mathbf y}$, where $\hat{\mathbf y}$ is the unit vector along $y$
and $p_0$ is dipole moment per unit out-of-plane length (SI unit C). Let $a$ be
the lattice spacing. The aligned lattice has vertically registered rows; in the
staggered lattice, alternating rows shift by $\pm a/4$, giving a row-to-row
offset $a/2$. Under the retention defined in
Sec.~\ref{subsec:operational_cutoff}, this $O(a)$ shift lies outside the
retained bulk band because $a\ll\ell$. At the boundary, we impose the same
sharp-interface profile $\mathbf P_0\chi_\Omega$, with $\Omega$ fixed
independently of the outermost dipoles. Hence
\begin{equation}
\begin{aligned}
    \left\langle\mathbf p_{\rm mic}^{s}\right\rangle_\ell
    &=
    \mathbf P_0
    =
    \frac{p_0}{a^2}\hat{\mathbf y},
    \qquad
    s\in\{\mathrm{al},\mathrm{st}\},
    \\
    \mathbf P(\mathbf x)
    &=
    \mathbf P_0\chi_\Omega(\mathbf x).
\end{aligned}
    \label{eq:fixed_macro_polarization}
\end{equation}
The label $s=\mathrm{al}$ or $\mathrm{st}$ identifies the aligned or staggered
registry. The registry shift therefore changes only the deleted polarization
complement $\delta\mathbf p^{s}$, its associated near-field complement
$\delta\mathbf e^{s}$, and the unresolved boundary termination---precisely the
microscopic quantities entering $\mathbf r^{\rm mic}$ in
Eq.~\eqref{eq:boundary_mixed_correlation_terms}. The retained state $\mathbf
S_{\rm EM}$ remains the same in smooth bulk and at the prescribed sharp
boundary. At fixed $\mathbf P_0$, $a$ only sets the representative microscopic
scale; Appendix~\ref{app:boundary_cavity_method} verifies scale covariance of
the normalized benchmark.

To reconstruct the omitted near-field contribution without resolving every
dipole in the macroscopic body, we use a matched multiresolution cavity. The
common far field remains at continuum resolution. Around a representative
boundary site, a finite smooth neighborhood is replaced by the actual dipoles of
each registry. At each cavity size, the correction is the force from the actual
dipoles minus the force of the matched smooth neighborhood. The cavity is
enlarged until the accumulated correction converges, after which the result is
averaged along the macroscopic boundary. Classical local-field cavity
decompositions are established \cite{Lorentz1915,Jackson1999,Zangwill2013},
while related atomistic--continuum and long-range electrostatic coupling
frameworks provide fine/coarse, overlap, and subtraction ingredients
\cite{ParkDevelWang2011,%
MarshallDayal2014,%
XiaoBelytschko2004,%
MillerTadmor2009}. The specific actual-minus-smooth boundary reconstruction used
here is our diagnostic implementation. Appendix~\ref{app:boundary_cavity_method}
gives the exact matched subtraction, convergence tests, and scale-covariance
check. Bulk symmetry cancels the correction, whereas boundary termination leaves
\begin{equation}
    \mathbf t_{\rm em}
    =
    \mathbf{t}_{\text{fld}}
    +
    \Delta\mathbf{t},
    \qquad
    \Delta\mathbf{t}
    =
    \langle \Sigma \Delta\mathbf{F}_{\text{cavity}}\rangle_S ,
    \label{eq:real_boundary_traction}
\end{equation}
Here $\Delta\mathbf F_{\rm cavity}$ is the actual-minus-smooth local force
defect defined in Eq.~\eqref{eq:appendix_cavity_defect_subtraction}, $\Sigma$
accumulates defects through the boundary layer, and $\langle\cdot\rangle_S$
performs the surface averaging and normalization specified in
Eq.~\eqref{eq:appendix_surface_homogenization}. For the benchmark below,
$\Delta\mathbf t\equiv\Delta\mathbf t_{\partial\Omega}$ in
Eq.~\eqref{eq:full_boundary_projection_residual}.

For comparison with the common field-first baseline shown in
Fig.~\ref{fig:macroscopic_comparison}(a), define
\begin{equation}
    \hat t
    =
    \frac{t_y}{t_{\mathrm{fld}}},
    \qquad
    \widehat{\Delta t}
    =
    \frac{\Delta t_y}{t_{\mathrm{fld}}},
    \label{eq:normalized_boundary_traction}
\end{equation}
Here $t_y=\mathbf t_{\rm em}\cdot\hat{\mathbf y}$ and $\Delta t_y=\Delta\mathbf
t\cdot\hat{\mathbf y}$ are the top-boundary components, and $t_{\rm fld}=\mathbf
t_{\rm fld}\cdot\hat{\mathbf y}>0$ is their common outward self-field reference
from Eq.~\eqref{eq:field_first_sharp_profile_candidate}.

Let $x_{\rm al}$ and $x_{\rm st}$ denote the aligned and staggered
representatives. The controlled result is
\begin{equation}
\boxed{
\begin{aligned}
    \mathbf S_{\rm EM}(x_{\rm al})
    &=
    \mathbf S_{\rm EM}(x_{\rm st})
    =
    \mathbf S_{\rm EM},
    \\
    \mathcal C_T^{\rm al}
    &=
    \mathcal C_T^{\rm st},
    \\
    \mathbf t_{\rm em}^{\rm al}
    &\ne
    \mathbf t_{\rm em}^{\rm st}.
\end{aligned}
}
    \label{eq:mechanism2_same_state_nonunique_load}
\end{equation}
Because the retained inputs and $\mathcal C_T$ are fixed by construction, the
unequal tractions in Eq.~\eqref{eq:mechanism2_same_state_nonunique_load} isolate
$\mathcal C_P$. The missing information is the boundary registry and
termination, or an equivalent reduced correction not contained in $\mathbf
S_{\rm EM}$.

Figure~\ref{fig:macroscopic_comparison} gives the quantitative witness. The
common self-field baseline is $\hat t=+1.00$. Restoring the aligned neighborhood
gives $\widehat{\Delta t}\simeq-1.149$ and $\hat t\simeq-0.149$, whereas the
staggered neighborhood gives $\widehat{\Delta t}\simeq-0.855$ and $\hat
t\simeq+0.145$. The sign change follows from the near-field gradient sampled by
a boundary dipole: an aligned top dipole lies above a direct neighbor and
receives a strong inward correction, whereas staggering replaces that neighbor
by two diagonal neighbors and weakens the correction. Distant dipoles produce
the common smooth field, the interior defect vanishes in the large-window limit,
and boundary termination leaves the retained traction. The endpoint-anchored
local trace in Fig.~\ref{fig:macroscopic_comparison}(d) illustrates continuous
registry sensitivity.

The difference is the retained contribution of $\mathbf r^{\rm mic}$ in
Eq.~\eqref{eq:boundary_mixed_correlation_terms}, which is omitted by the
field-first projection but whose unresolved-layer integral survives the
retention rule in Eq.~\eqref{eq:retained_continuum_load_definition}. Because a
sharp interface has no unique spectral split, the cavity reconstruction
determines the total $\Delta\mathbf t$ without assigning it uniquely to any
individual term in $\mathbf r^{\rm mic}$.

Pressure-to-tension reversals caused by microscopic lattice structure or
symmetry have been reported previously \cite{WangNgXiaoChan2016}. Related
microstructure-dependent contributions can also appear as bulk or internal force
densities when symmetry does not cancel them
\cite{SunWangNgZhouChan2015,WangWangNg2018}. The contribution here is the
controlled localization of the boundary-traction difference in a fixed-dipole
equal-state pair and the identification of the missing information with
$\mathcal C_P$.

If the residual affects the selected output above the target accuracy, $\mathcal
C_P$ must be supplied through structural data, a reduced correction,
multiresolution reconstruction, or a validated enriched macroscopic law; if it
is negligible, the validated macroscopic load law remains sufficient.
Section~\ref{sec:closure_generation} develops this audit and the available
closure routes.
\FloatBarrier
\section{When Closure Is Needed and How to Supply It}
\label{sec:closure_generation}

Sections~\ref{sec:mechanical_transmission} and \ref{sec:near_field_geometry}
identify two ordered closure problems: carrier-to-host transmission $\mathcal
C_T$ and projection closure $\mathcal C_P$. This section turns that distinction
into an output-first closure audit and summarizes how either unresolved closure
can be supplied.

\subsection{Output-First Closure Audit}
\label{subsec:operational_closure_audit}

The audit stops as soon as the selected output is closed:
\begin{enumerate}
    \item Declare the receiving system or host $H(\mathbf v)$, the requested
mechanical output, its resolution, and the target accuracy. If a global balance
already fixes the requested total force or torque on that receiving system, no
local closure is needed. A force on a selected constituent or subsystem may
still require the following steps.
    \item If localization is required, establish how the active carrier loading
reaches the host, thereby fixing $\mathcal C_T$. If that transmission is
output-relevant but unresolved, a material-support, momentum-transfer, or
carrier-kinetic model must be supplied; finer electromagnetic resolution alone
cannot determine the host load.
    \item With $\mathcal C_T$ fixed or irrelevant, use
Eq.~\eqref{eq:retained_continuum_load_definition} to test whether
electromagnetic retention deletes source--field structure whose retained bulk or
surface contribution changes the selected output above the target tolerance. If
not, the validated macroscopic load law is sufficient. If it does, supply
$\mathcal C_P$.
\end{enumerate}

Three cases make the projection audit concrete. (i) The retained bulk residual
vanishes for fixed microscopic moments in a prescribed external field that is
smooth across their support:
Eq.~\eqref{eq:fixed_polarization_smooth_external_decision} gives $(\mathbf
P\cdot\nabla)\mathbf E_{\rm ext}$, and no $\mathcal C_P$ is required. (ii) A
residual may exist, but the audit still stops if symmetry cancels it, the
selected observable integrates it out, or it lies below the target tolerance.
(iii) $\mathcal C_P$ is required only when unresolved source--field
correlations---such as a polarization self-field at a sharp interface or an
imposed near field varying on the microscopic scale---survive the retention in
Eq.~\eqref{eq:retained_continuum_load_definition} and change the retained bulk
force density or traction above that tolerance. Field origin is therefore not
the criterion.

\subsection{Supplying the Missing Closure}

Only after the audit identifies an unresolved closure is a closure route
required. A failed $\mathcal C_T$ calls for the relevant support, carrier
kinetics, or momentum-transfer path; a failed $\mathcal C_P$ calls for the
relevant source--field correlation, registry, termination, near-field
neighborhood, or an output-equivalent reduced correction. The diagnostic
identifies these requirements; a material model or measurements must supply the
corresponding closure data. The following three route families are a practical
synthesis of established approaches and may be combined.

\noindent\textbf{1. Direct multiresolution reconstruction.}
Scale separation often permits a representative bulk or interface cell rather
than resolution of the entire body. Established atomistic--continuum coupling
methods supply fine/coarse partitions, matched or overlap regions, subtraction
rules that avoid double counting, and cell-size convergence tests
\cite{XiaoBelytschko2004,MillerTadmor2009}. Electromechanical and long-range
electrostatic extensions treat field-mediated interactions
\cite{ParkDevelWang2011,MarshallDayal2014}, while particle-resolved
force-density calculations provide related local benchmarks \cite{Markel2023}.
Appendix~\ref{app:boundary_cavity_method} illustrates one implementation for
$\mathcal C_P$: it fixes the retained state and $\mathcal C_T$, reconstructs
only the deleted boundary neighborhood, and tests convergence, bulk
cancellation, registry dependence, and scale covariance. These checks establish
consistency within the prescribed microscopic model; validation for a specific
real material remains open. Analogously, direct reconstruction can supply
$\mathcal C_T$ when the resolved model includes carrier collisions, contacts,
supports, and momentum exchange.

\vspace{0.5em}
\noindent\textbf{2. Energy or constitutive closure.}
A deformation-dependent free energy, stress law, or enriched continuum model can
encode the output-relevant effect of deleted structure without reconstructing
that structure explicitly. Classical and finite-deformation electroelasticity
provide established examples \cite{ToupinElasticDielectric1956,%
LandauLifshitzVol8,%
HausMelcher1989,%
Melcher1981,%
McMeekingLandis2005,%
SuoZhaoGreene2008,%
DorfmannOgden2017,%
ZhaoSuo2010PRL}; magneto-electro-elastic, electrostrictive, magnetostrictive,
and switching models illustrate how additional constitutive variables or
evolution laws enter \cite{Liu2014Energy,%
PartanenAnghinoniAstrathTulkki2023,%
KatuseleMajidiSharmaDayal2025,%
BalakrishnaHuberLandis2014,%
DanielHubertBuironBillardon2008,%
CaoCai2005}. For $\mathcal C_P$, the chosen state must encode both the
unresolved contribution and how it changes under the retained deformation;
relations such as $\mathbf D(\mathbf E)$, $\mathbf P(\mathbf E)$, or $\mathbf
M(\mathbf H)$ alone need not suffice. A specified free energy closes only its
stated reversible material class; dissipative, hysteretic, switching, or
evolving systems also require the corresponding history and evolution laws.

\vspace{0.5em}
\noindent\textbf{3. Experimental or inverse closure.}
When microscopic structure is inaccessible, measured force, deformation,
displacement, or modal response can be combined with a forward mechanical model
to identify an effective traction or stress law and its parameters.
Drop-deformation experiments \cite{Torza1971,VizikaSaville1992}, optical bulk
and surface-force measurements \cite{AstrathEtAl2022}, and solid
electromechanical or optomechanical tests
\cite{WangWangZhangChanChan2018,XiEtAl2021} provide relevant observables;
broader experimental comparisons of electromagnetic force models are given in
Refs.~\cite{Reich2017,Rickert2023}. Such data generally identify only the
combined state-to-load map, not $\mathcal C_T$ and $\mathcal C_P$ separately.
The resulting closure is therefore limited to the stated material, geometry,
loading range, mechanical model, and output, and should be validated under
independent loading paths or geometries.

The routes may also form a sequence: local reconstruction can generate a reduced
constitutive correction, and experiments can calibrate or validate it. A
material-specific test would compare predictions from a chosen macroscopic load
model before and after supplying the identified closure information. Independent
measurements or a separately validated microscopic calculation would provide the
reference for the same mechanical observable. The least demanding validated
route, or combination of routes, that closes the selected output is sufficient.
The audit therefore does not rank named force or stress expressions; it asks
whether a chosen law, together with its recipient, transmission, interface, and
retention assumptions, fixes or renders irrelevant $\mathcal C_T$ and $\mathcal
C_P$ for the declared material, resolution, and output.
\section{Conclusion}

We developed an output-first diagnostic for deciding whether a retained
electromagnetic description supplies the local load required for a declared
receiving system, mechanical output, resolution, and tolerance. The four-stage
handoff first identifies the selected carrier Lorentz-force ledger and receiving
host $H(\mathbf v)$. Once the reference model, selected ledger and host,
declared output, and continuum-retention convention are fixed, it factorizes any
remaining closure need into the ordered, noninterchangeable
stage~(2)-to-stage~(3) transmission question $\mathcal C_T$ and, after
transmission and the microscopic host-load law are fixed, the
stage~(3)-to-stage~(4) projection question $\mathcal C_P$. This factorization is
conditionally exhaustive for missing closure in the declared handoff;
reference-model, constitutive, and numerical errors lie outside that
classification. The ordering has an operational consequence: electromagnetic
refinement cannot determine an unspecified transmission map, whereas fixing
transmission cannot recover source--field structure deleted before the local
load is formed.

Two controlled equal-state witnesses isolate these questions. Mechanism~I fixes
the retained electromagnetic state and retained projection of the
prescribed-field carrier loading while changing support topology; the resulting
host-load difference isolates $\mathcal C_T$. Mechanism~II fixes $\mathcal C_T$,
the retained fields, continuum body, and microscopic host-load law while
changing deleted microscopic registry, whose bulk contribution cancels but whose
boundary termination produces different retained tractions; this difference
isolates $\mathcal C_P$. The source--field expansion localizes the projection
residual and distinguishes smooth-bulk averaging from unresolved-interface
retention, while the matched actual-minus-smooth reconstruction verifies
convergence, bulk cancellation, and scale covariance within the line-dipole
benchmark. These are structural nonuniqueness results within the declared
comparison classes; the reported tractions are not universal material
predictions.

The resulting minimum-closure audit stops if global balance fixes the requested
total force or torque. If localization remains necessary, it establishes
$\mathcal C_T$ before testing whether deleted source--field structure leaves a
bulk or surface residual that affects the selected output above tolerance. For
fixed microscopic moments in a prescribed field smooth across their support, the
external-field contribution is already closed; other residuals may cancel by
symmetry, be integrated out by the observable, or fall below tolerance. An
unresolved $\mathcal C_T$ requires support, momentum-transfer, or
carrier-kinetic information, whereas an unresolved $\mathcal C_P$ requires the
relevant source--field correlation or an output-equivalent correction supplied
through reconstruction, a constitutive model, or inverse calibration. For the
declared material class and task, a validated macroscopic load law is sufficient
whenever transmission is fixed or irrelevant and every output-relevant residual
is negligible or already represented.

\noindent\textbf{Data and code availability:} The corrected code, numerical
data, and validation record are available in the versioned reproduction package
on Zenodo \cite{SchulteWesthoffZenodo2026}.

\clearpage
\appendix
\onecolumngrid

\section{Local-Cavity Reconstruction Protocol and Boundary Convergence}
\label{app:boundary_cavity_method}

\noindent\textit{Purpose and scope.}
This appendix reconstructs the traction defect in
Fig.~\ref{fig:macroscopic_comparison} at the fixed retained state, transmission,
host-load law, and interface convention specified in
Sec.~\ref{sec:near_field_geometry}. Scale separation permits the common far
field to remain at continuum resolution while a finite, registry-sensitive
neighborhood is restored and enlarged to convergence. Classical electromagnetic
cavity decompositions \cite{Lorentz1915,Jackson1999,Zangwill2013} and related
atomistic--continuum coupling methods \cite{ParkDevelWang2011,%
MarshallDayal2014,%
XiaoBelytschko2004,%
MillerTadmor2009} provide the background. Their combination here reconstructs
the stage~(4) traction defect; it is not an independent force law or a
simulation of the complete microscopic body.

\begin{figure}[htbp]
    \centering
    \includegraphics[width=0.95\textwidth]{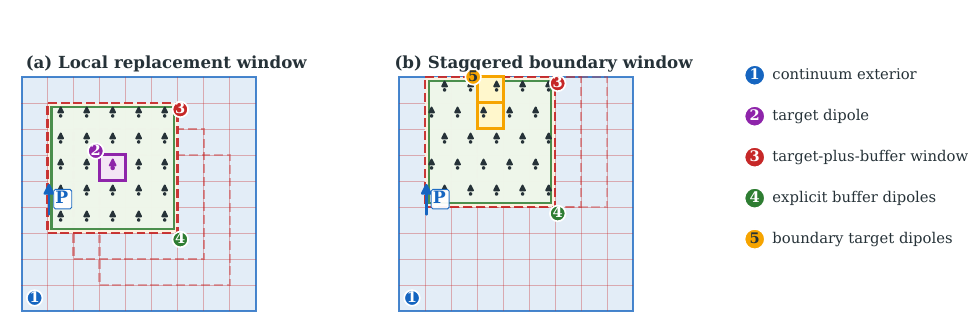}
    \caption[Matched continuum--dipole replacement.]{Matched continuum--dipole
replacement. The blue grid is the common continuum envelope, with one cell per
line dipole. \textbf{(a)} Aligned interior target and translated
target-plus-buffer windows. \textbf{(b)} Staggered $5\times5$ boundary window;
yellow reference cells are accumulated through the boundary layer, while their
dipoles shift inside them. In each window the smooth contribution is subtracted,
actual dipoles are inserted, and the target self term is omitted. Computational
assistance is disclosed in Appendix~\ref{app:boundary_cavity_method}.}
    \label{fig:partitioning_schematic}
\end{figure}

\noindent\textit{Matched replacement.}
The retained body $\Omega$ and its smooth continuum grid are fixed first,
independently of microscopic row shifts, with one continuum cell matched to one
line dipole. The smooth model assigns $(\mathbf P\cdot\nabla)\mathbf E$ and the
common sharp-interface traction; the microscopic model assigns $(\mathbf
p_i\cdot\nabla)\mathbf e$ to target dipole $i$, with $\mathbf e$ denoting the
regular microscopic field acting on that target. For each target,
Fig.~\ref{fig:partitioning_schematic} keeps the full smooth load, subtracts the
smooth contribution of an $N\times N$ target-plus-buffer window ($N$ cells along
each direction), and inserts the actual dipoles in that window. The target self
term is omitted. Only this neighborhood is resolved microscopically; the
exterior remains the same continuum far field for both registries. This fixed
envelope isolates registry: if the boundary were instead defined by the
outermost dipoles, shifting the rows would also change the retained geometry and
polarization profile, so any load difference could reflect a different
macroscopic body rather than the unresolved boundary registry.

For target cell $i$, the matched reference load is
\begin{equation}
    \begin{aligned}
    \mathbf{F}_{i}^{\text{ref}}(N)
    &=
    \underbrace{\mathbf{F}_{i,\text{cont,full}} -
\mathbf{F}_{i,\text{cont,cavity}}(N)}_{\text{continuum far field}}
    +
    \underbrace{\mathbf{F}_{i,\text{disc,cavity}}(N)}_{\text{discrete near
field}} .
    \end{aligned}
    \label{eq:appendix_target_partition}
\end{equation}
Here $\mathbf F_{i,\rm cont,full}$ is the full smooth cell load, $\mathbf
F_{i,\rm cont,cavity}$ is its contribution from the local window, and $\mathbf
F_{i,\rm disc,cavity}$ is the force from the actual dipoles in that window. The
first two terms retain the common continuum exterior; the last restores the
deleted neighborhood. Relative to the full smooth cell load, the local defect is
therefore
\begin{equation}
    \Delta\mathbf{F}_{i}(N)
    =
    \mathbf{F}_{i,\text{disc,cavity}}(N)
    -
    \mathbf{F}_{i,\text{cont,cavity}}(N) .
    \label{eq:appendix_cavity_defect_subtraction}
\end{equation}
At finite $N$, Eq.~\eqref{eq:appendix_cavity_defect_subtraction} is the actual
neighborhood minus the smooth neighborhood it replaces. Its converged boundary
sum reconstructs Eq.~\eqref{eq:full_boundary_projection_residual}. Because a
sharp interface has no cutoff-independent spectral gap, the total correction
cannot be assigned uniquely to the high--high term in
Eq.~\eqref{eq:boundary_mixed_correlation_terms}; mixed low--high terms may also
contribute. Both continuum terms use the same cell envelope and polarization
magnitude $P=|\mathbf P_0|=p_0/a^2$: $(\mathbf P\cdot\nabla)\mathbf E$ is
integrated over matched bulk cells, and $(\hat{\mathbf n}\cdot\mathbf
P)^2/(2\epsilon_0)$ is assigned to top and bottom boundary cells.

\noindent\textit{Line-dipole force model.}
The microscopic input $\mathbf F_{i,\rm disc,cavity}$ uses the same
two-dimensional pair law in both registries. All dipoles are $p_0\hat{\mathbf
y}$ and forces are per unit out-of-plane length. For target $i$ and source $j$,
let $\Delta x=x_i-x_j$, $\Delta y=y_i-y_j$, and $r^2=\Delta x^2+\Delta y^2$.
With $\mathbf e_j$ the field of source $j$ evaluated at target $i$, applying
$\mathbf F_{ij}=(\mathbf p_i\cdot\nabla)\mathbf e_j=p_0\partial_{\Delta
y}\mathbf e_j$ to the line-dipole field gives
\begin{equation}
    \mathbf{F}_{ij}
    =
    \frac{p_0^2}{2\pi\epsilon_0}
    \left(
    \frac{2\Delta x(\Delta x^2-3\Delta y^2)}{r^6},
    \frac{2\Delta y(3\Delta x^2-\Delta y^2)}{r^6}
    \right),
    \qquad j\neq i,
    \label{eq:appendix_line_dipole_pair_force}
\end{equation}
Thus $\mathbf F_{i,\rm disc,cavity}(N)=\sum_{j\in C_i(N),\,j\neq i}\mathbf
F_{ij}$, where $C_i(N)$ is the set of dipoles in the $N\times N$ window. The
self term is omitted. Only the neighbor separations change between registries.

\noindent\textit{Boundary accumulation and convergence.}
The odd window size $N$ is a convergence parameter, not a material parameter:
increasing it restores more of the deleted neighborhood while leaving the
continuum exterior fixed. For each $N$, translationally equivalent targets share
one defect, so only inequivalent environments are evaluated. The aligned lattice
has five classes---bulk, top, bottom, left, and right---while the staggered
lattice has seven because each side termination splits into two classes.

\begin{figure}[htbp]
    \centering
    \includegraphics[width=0.98\textwidth]{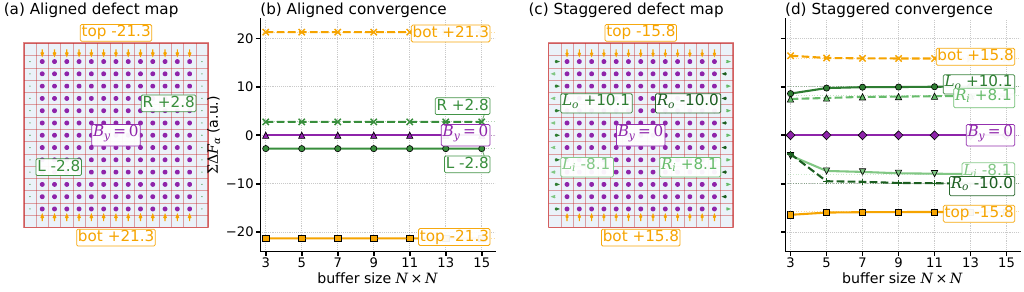}
\caption[Local-cavity convergence for aligned and staggered
lattices.]{Local-cavity convergence for the two registries. \textbf{(a,c)}
Accumulated $N=15$ boundary defects mapped to representative boundary cells;
purple denotes bulk, yellow denotes top/bottom, and green denotes side
terminations. \textbf{(b,d)} Signed accumulated component $\Sigma\Delta
F_\alpha$ versus $N$, with $\alpha=y$ for top/bottom and $\alpha=x$ for sides;
a.u. denotes the common calculation units used for $T_{\rm fld}$ in
Eq.~\eqref{eq:appendix_top_normalization}. The bulk curve $B_y$ is the central
vertical component; the horizontal finite-window residual is documented in the
reproduction package. Boundary corrections differ between registries.
Computational assistance is disclosed in
Appendix~\ref{app:boundary_cavity_method}.}
    \label{fig:delta_force_convergence_lattices}
\end{figure}

An interior window has one central target
[Fig.~\ref{fig:partitioning_schematic}(a)]. At a flat boundary, one
representative normal column contains $(N-1)/2$ boundary-layer targets
[Fig.~\ref{fig:partitioning_schematic}(b)]. They share a surface-anchored
window, with the remaining cells providing the buffer; increasing $N$ enlarges
both the target layer and the buffer, and convergence is checked on their
accumulated defect. For a boundary segment $S$, let $\mathcal B_S$ contain all
boundary-layer target indices in one periodic repeat of tangential length $L_S$.
Then the surface homogenization in Eq.~\eqref{eq:real_boundary_traction} is
\begin{equation}
    \Delta\mathbf t_S(N)
    =
    \frac{1}{L_S}
    \sum_{i\in\mathcal B_S}\Delta\mathbf F_i(N).
    \label{eq:appendix_surface_homogenization}
\end{equation}
Here $\Delta\mathbf t_S(N)$ is the traction correction for that repeat at window
size $N$. For top and bottom, $L_S=a$; the staggered side classes repeat over
$2a$. In Fig.~\ref{fig:delta_force_convergence_lattices}, $L_o,L_i,R_o,R_i$
denote outward- and inward-shifted classes at the left and right boundaries. For
the representative top column, $T_{\rm fld}=t_{\rm fld}a$.

We plot $N=3,5,\ldots,15$ and check larger windows through $N=61$. Both
registries use identical continuum cell integrals and
Eq.~\eqref{eq:appendix_line_dipole_pair_force}; the common exterior cancels from
the defect. Increasing $N$ from 15 to 61 changes the staggered normalized top
traction by less than $6\times10^{-4}$ and the aligned value by less than
$8\times10^{-8}$. The sign contrast is stable; staggered side classes converge
more slowly and are retained as diagnostics. The plotted central vertical
component $B_y$ vanishes to numerical precision; the staggered finite-window
horizontal residual decreases toward zero. Independent quadrature, full-vector
bulk, and rectangular-window checks are provided in the reproduction package.
The $r^{-3}$ pair-force tail is absolutely convergent for a fixed target;
convergence of accumulated boundary sums is assessed separately for the tested
window families.

\begin{samepage}
\noindent\textit{Normalization and scale covariance.}
Let $T_{\rm fld}$ be the common retained self-field top traction integrated over
the representative surface column. Adding the converged defect gives
\begin{equation}
    \hat t_{\mathrm{top}}
    =
    1
    +
    \frac{\Sigma\Delta F_{\mathrm{top}}}{T_{\mathrm{fld}}}.
    \label{eq:appendix_top_normalization}
\end{equation}
\end{samepage}
Here $\Sigma\Delta F_{\rm top}$ is the summed $y$-component of the defects in
the representative top column, and $\hat t_{\rm top}$ is the $\hat t$ of
Eq.~\eqref{eq:normalized_boundary_traction}. With $a=0.3$, $p_0=1$, and
$\epsilon_0=1$ in calculation units, we use the exact normalization $T_{\rm
fld}=p_0^2/(2\epsilon_0a^3)$. For $N=15$, the aligned and staggered top defects
are approximately $-21.28$ and $-15.83$, yielding normalized top tractions $\hat
t_{\rm top}\simeq-0.149$ and $+0.145$, respectively.

The field-only side traction is zero, so no side baseline normalization is used.
The class-resolved lateral defects in
Fig.~\ref{fig:delta_force_convergence_lattices}(c,d) are retained as convergence
diagnostics; the main witness and the quoted normalized values use the
top-normal traction.

\noindent\textit{Registry-shift trace.}
Here $\Delta x$ denotes the relative lateral shift between neighboring rows. The
endpoint values at $\Delta x/a=0$ and $1/2$ in
Fig.~\ref{fig:macroscopic_comparison}(d) are the $N=15$ cavity estimates checked
above. At intermediate shifts, the plotted curve evaluates the vertical force on
a boundary target from a three-row, 14-neighbor stencil and maps this continuous
local signal to the two endpoint tractions. It therefore illustrates continuous
local registry sensitivity, rather than a full cavity reconstruction at every
intermediate shift.

Under a uniform rescaling of the idealized line-dipole lattice at fixed retained
$\mathbf P$, $p_0=|\mathbf P|a^2$. Writing $F_{ij}$, $\Delta F$, and $\Delta t$
for the corresponding force and traction magnitudes, the pair force and boundary
traction then scale as
\[
    F_{ij}
    \sim
    \frac{p_0^2}{\epsilon_0 a^3}
    \sim
    \frac{|\mathbf{P}|^2 a}{\epsilon_0},
    \qquad
    \Delta t
    \sim
    \frac{\Delta F}{a}
    \sim
    \frac{|\mathbf{P}|^2}{\epsilon_0}
    \sim
    t_{\mathrm{fld}} .
\]
Thus $\Delta t/t_{\rm fld}$ is independent of $a$. Together, buffer convergence,
bulk cancellation, the converged endpoint contrast, and scale covariance support
this fixed-dipole benchmark internally, not as an algorithm-independent or
material-specific prediction. Other source models require their own closure and
validation.

\noindent\textit{Computational assistance.}
At the author's direction, OpenAI Codex (GPT-6) assisted with the code audit,
validation scripts, figure revisions, and associated methodological text. The
resulting calculations were checked against pair-energy derivatives, independent
quadrature, symmetry, and convergence controls recorded in the reproduction
package.

\twocolumngrid

\end{document}